\documentclass[aps,pra,reprint,superscriptaddress,floatfix]{revtex4-2}

\usepackage{graphicx}
\usepackage{xcolor}
\usepackage{amsmath,amssymb}
\usepackage[colorlinks=true,citecolor=.,urlcolor=.,linkcolor=.]{hyperref}

\begin{document}

\title{From Bloch Oscillations to Quantum Walks in a Kicked Wannier--Stark Lattice}

\author{Liwei Duan}\email{duanlw@zjnu.edu.cn}
\affiliation{Department of Physics, Zhejiang Normal University, Jinhua 321004, China}

\date{\today}

\begin{abstract}
	We propose a discrete-time quantum walk in a one-dimensional Wannier--Stark
	lattice driven by spatially staggered kicks synchronized with the half Bloch
	period.  The two coin states are encoded in wave packets near the center and
	boundary of the Brillouin zone, eliminating the need for an additional
	internal degree of freedom.  Each kick coherently mixes the two quasimomentum
	sectors separated by $\pi$, while the subsequent Wannier--Stark evolution
	moves them in opposite real-space directions and exchanges their
	quasimomentum labels.  Repetition of this coin--shift--exchange sequence
	converts a Bloch oscillation into a coherently branching quantum walk.  Using
	the exact single-band evolution together with wave-packet simulations, we
	identify three representative regimes controlled by the kick strength $\theta$:
	bounded Bloch oscillations at $\theta=0$, a balanced quantum walk with
	ballistic spreading at $\theta=\pi/2$, and directed transport under complete
	quasimomentum exchange at $\theta=\pi$.  The protocol establishes a direct
	connection between Bloch oscillations, quantum-walk dynamics, and directed
	transport in a single-band lattice.
\end{abstract}

\maketitle

\section{Introduction}
\label{sec:introduction}

Discrete-time quantum walks provide a simple setting in which
superposition and interference qualitatively reshape transport.  In the
standard walk process, a unitary mixing of two coin states alternates
with a coin-dependent displacement of the walker~\cite{Aharonov1993,Kempe2003}.
Interference among the resulting paths produces ballistic rather than
diffusive spreading and supports applications in quantum algorithms, quantum
simulation, and Floquet topology~\cite{VenegasAndraca2012,Kitagawa2010}.
The same coin--shift structure has also been generalized to quantum walks
with nonorthogonal walker states, including coherent states arranged along
a line or a circle~\cite{Matjeschk2012,Sanders2003}, and to quantum walks on curved
phase spaces, such as the Bloch sphere and SU(1,1) phase
space~\cite{Duan2022,Duan2023PRA}.

Quantum walks have been proposed and realized with trapped atoms and interacting
particles in optical lattices~\cite{Karski2009,Preiss2015},
Bose--Einstein condensates in momentum-space lattices
~\cite{Alberti2017,Dadras2018,Xie2020}, and photonic networks.  In particular,
photonic quantum walks have become versatile simulators of non-Hermitian
dynamics, enabling the observation of parity--time-symmetric edge states
~\cite{Xiao2017}, non-Bloch topological invariants~\cite{Wang2021}, and
spectral-geometry-induced self-acceleration~\cite{Xue2024}.  More recent
experiments have demonstrated full-state revivals~\cite{Huo2025} and
criticality-enhanced sensing~\cite{Xiao2026}.
Quantum-walk platforms have also demonstrated nearly perfect transmission
and transformation of entangled states through engineered topological
channels~\cite{Wang2022LPR}. Inverse-designed channels extend high-fidelity
state manipulation to non-Hermitian quantum walks~\cite{Tang2022PRR}.

Most discrete-time quantum-walk realizations use physically distinct degrees
of freedom: a spatial or momentum coordinate represents the walker, whereas an
internal state, spin, or polarization provides the coin. This separation
offers flexible control but requires an internal-state rotation to be
coordinated with a state-dependent translation. Encoding the coin in the lattice
motion provides an alternative. Here the question is how a tunable coin
operation and conditional propagation can be implemented by synchronizing
staggered pulses with Bloch dynamics.

A natural setting for this purpose is the Wannier--Stark lattice. A
particle in a periodic lattice subject to a constant force forms a
Wannier--Stark ladder and undergoes Bloch oscillations rather than unbounded
acceleration~\cite{Wannier1960,Hartmann2004}. Such oscillations and their extensions have been
observed in both quasimomentum and position space
~\cite{BenDahan1996,Haller2010,Geiger2018}. Bloch-oscillating spinor atoms can
realize quantum walks through spin-dependent transport and coherent
internal-state driving~\cite{Witthaut2010}, whereas a binary superlattice under
an ac force can realize a Bloch–Zener quantum walk in
which two minibands serve as the coin states~\cite{Longhi2012}. Static fields applied to predefined quantum walks
can additionally generate revivals, localization, ballistic windows, and
topological Bloch oscillations~\cite{Cedzich2013,Arnault2020,Upreti2020}.
Related wave-packet control schemes exploit branch mixing or parameter
reversal for refocusing in quantum time mirrors and lattice
echoes~\cite{Szpak2019,Longhi2017,Reck2017}.
Floquet Landau--Zener tunneling coherently splits wave packets into
multiple branches~\cite{Wang2023Floquet}.
Periodic force reversal produces directed transport~\cite{Breid2007},
while control of the staggered onsite potential in binary lattices
enables periodic jumps and directed
motion~\cite{Duan2023PRB,Xu2026}.

Here we implement a single-band quantum walk by synchronizing
spatially staggered kicks with half-Bloch-period propagation.
Each kick supplies a tunable coin rotation by coherently mixing
two quasimomentum sectors separated by $\pi$, while the subsequent
evolution under a constant force moves their wave packets in opposite
directions and exchanges their quasimomentum labels. Varying the kick strength connects bounded Bloch oscillations,
quantum-walk spreading, and directed transport.

Between kicks, the system evolves solely under the Wannier--Stark
Hamiltonian, without a static staggered onsite offset.
The underlying field-free lattice has one site per primitive cell and
a single Bloch band. Although the sectors $k$ and $k+\pi$ can be represented
as two folded branches, folding alone does not open a miniband gap.
This differs from the Bloch--Zener walk, where a persistent binary
superlattice produces two gapped minibands and Zener transitions supply
the coin rotation~\cite{Longhi2012}.
Both encodings use lattice motion as the effective coin; the
distinction lies in the driving protocol and the coin mechanism.
The staggered phase imprint can be implemented with a period-doubled
optical superlattice~\cite{SebbyStrabley2006,Chalopin2025}.

The remainder of this paper is organized as follows.
Section~\ref{sec:model} introduces the Wannier--Stark lattice with staggered kicks.
Section~\ref{sec:quantum_walk} relates the exact step dynamics to an
effective discrete-time coined quantum walk. Section~\ref{sec:bloch_to_walk} analyzes the three dynamical regimes,
and Sec.~\ref{sec:conclusion} presents the conclusions. Appendix~\ref{app:exact_wavepacket_displacement} derives the packet displacement from the exact propagator.

\section{Kicked Wannier--Stark model}
\label{sec:model}

\begin{figure*}[t]
\centering
\includegraphics[width=0.94\textwidth]{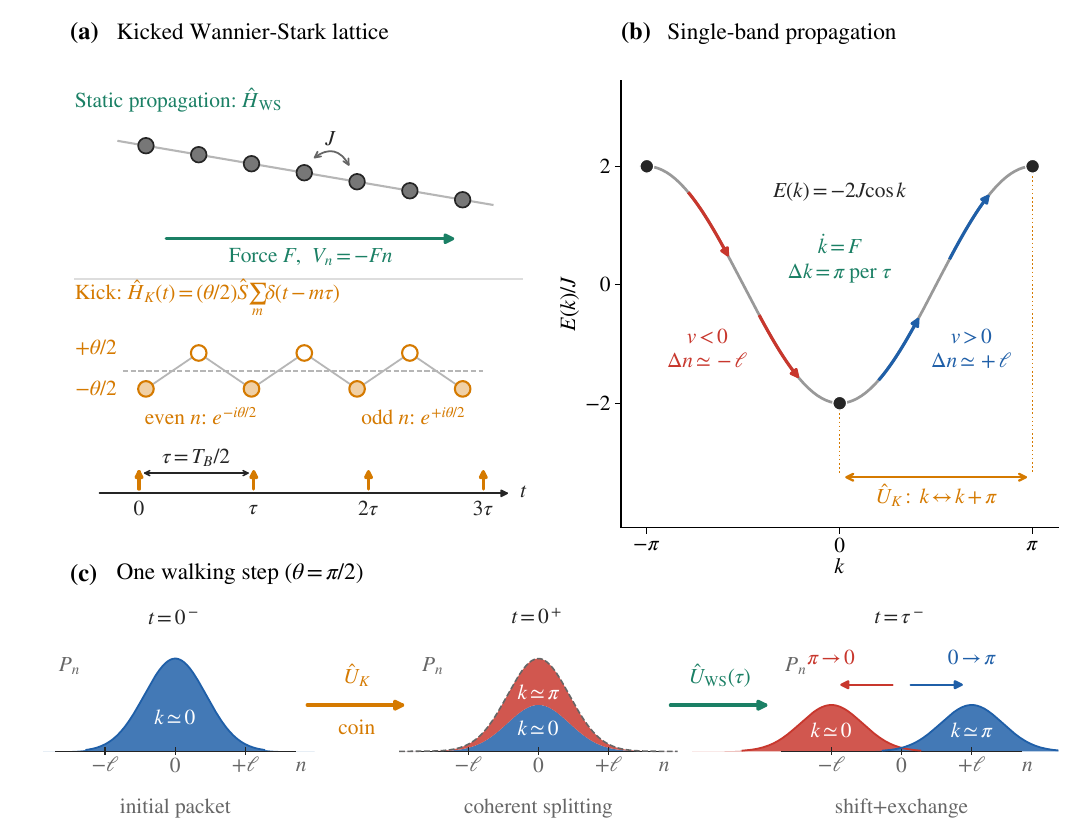}
\caption{Schematic of the quasimomentum-encoded quantum walk.
(a) The static Wannier--Stark chain $\hat H_{\mathrm{WS}}$ has hopping $J$ and onsite energies
$-Fn$. The alternating heights in the lower profile denote the staggered kick $\hat H_{\mathrm K}(t)$, which imprints phases $e^{\mp i\theta/2}$
on even and odd sites. Consecutive kicks are separated by $\tau=T_B/2$;
only $\hat H_{\mathrm{WS}}$ acts between them.
(b) The parent band $E(k)=-2J\cos k$. The orange arrow denotes kick-induced
coupling between $k$ and $k+\pi$, whereas the colored band arrows show
force-driven propagation with $\dot k=F$ and opposite group velocities.
(c) One step at $\theta=\pi/2$. Initially, the wave packet is centered
at $n=0$ and $k=0$. The kick creates a coherent, equal-weight
superposition of the $k\simeq0$ and $k\simeq\pi$ components without
changing the real-space density; the colored contributions are stacked
for clarity. The following half Bloch cycle separates the components
in real space and exchanges their quasimomentum labels:
the blue component reaches $n\simeq+\ell$, $k\simeq\pi$, and the red
component reaches $n\simeq-\ell$, $k\simeq0$, with $\ell=4J/F$.
}
\label{fig:model_protocol}
\end{figure*}

We consider a single particle in a one-dimensional tight-binding lattice
subject to a static force and a sequence of spatially staggered kicks.
The static force produces Wannier--Stark dynamics, while the staggered kicks
coherently mix two quasimomentum sectors. Throughout this paper, we set the
lattice constant and reduced Planck constant to unity, $a=\hbar=1$.
Figure~\ref{fig:model_protocol} summarizes the model and the
coin--shift--exchange protocol.

\subsection{Wannier--Stark lattice}
\label{subsec:ws_lattice}

The static Wannier--Stark Hamiltonian is
\begin{equation}
	\begin{split}
		\hat H_{\mathrm{WS}}
		={}&-J\sum_{n=-\infty}^{\infty}
		\left(
		|n+1\rangle\langle n|+|n\rangle\langle n+1|
		\right)
		\\
		&-F\sum_{n=-\infty}^{\infty}n|n\rangle\langle n|,
	\end{split}
	\label{eq:HWS}
\end{equation}
where $J$ is the nearest-neighbor tunneling amplitude, $F$ is the magnitude of the static force, and $|n\rangle$ denotes the Wannier state localized at site $n$ [Fig.~\ref{fig:model_protocol}(a)].

The Bloch states are defined by
\begin{equation}
	|k\rangle=\frac{1}{\sqrt{2\pi}}
	\sum_{n=-\infty}^{\infty}e^{ikn}|n\rangle,
	\qquad k\in(-\pi,\pi],
	\label{eq:bloch_states}
\end{equation}
and the energy dispersion at $F=0$ is
\begin{equation}
	E(k)=-2J\cos k,
	\label{eq:dispersion}
\end{equation}
as shown in Fig.~\ref{fig:model_protocol}(b).
The static force converts this Bloch band into an equally spaced Wannier--Stark ladder and produces Bloch oscillations rather than unbounded acceleration~\cite{Wannier1960,Hartmann2004}.  The Bloch frequency and period are
\begin{equation}
	\omega_B=F,
	\qquad
	T_B=\frac{2\pi}{F}.
	\label{eq:bloch_period}
\end{equation}
The single-band Wannier--Stark dynamics is well
established~\cite{Hartmann2004,Korsch2003}. For later use, the exact
single-band propagator generated by Eq.~\eqref{eq:HWS} can be written as
\begin{equation}
	\begin{split}
		\langle k'|\hat U_{\mathrm{WS}}(t)|k\rangle
		={}&\exp\!\left[
		i\frac{2J}{F}\left(\sin k'-\sin k\right)
		\right]
		\\
		&\times\delta_{2\pi}(k'-k-Ft),
	\end{split}
	\label{eq:ws_propagator}
\end{equation}
where $\hat U_{\mathrm{WS}}(t)=\exp(-i\hat H_{\mathrm{WS}}t)$
and $\delta_{2\pi}$ is the $2\pi$-periodic delta function. We choose the interval between consecutive kicks to be one half of a Bloch period,
\begin{equation}
	\tau=\frac{T_B}{2}=\frac{\pi}{F}.
	\label{eq:half_period}
\end{equation}
During this interval, every quasimomentum is shifted by $\pi$.  Equation~\eqref{eq:ws_propagator} then reduces to the particularly simple exact relation
\begin{equation}
	\hat U_{\mathrm{WS}}(\tau)|k\rangle
	=e^{-i\ell\sin k}|k+\pi\rangle,
	\qquad
	\ell\equiv\frac{4J}{F},
	\label{eq:half_period_map}
\end{equation}
where all quasimomenta are understood modulo $2\pi$.  The parameter $\ell$ will become the characteristic displacement of one walking step.

\subsection{Spatially staggered kicks}
\label{subsec:kick}

The static lattice is supplemented by an impulsive period-doubled potential,
\begin{equation}
	\begin{split}
		\hat H_{\mathrm K}(t)&=\frac{\theta}{2}\,\hat S\, \sum_{m\in\mathbb Z}\delta(t-m\tau),
	\end{split}
	\label{eq:kick_hamiltonian}
\end{equation}
with the staggered sublattice operator
\begin{equation}
	\hat S=\sum_{n=-\infty}^{\infty}(-1)^n|n\rangle\langle n|.
	\label{eq:staggered_operator}
\end{equation}
The periodic kicks introduce an impulsive, spatially staggered onsite potential, as illustrated in Fig.~\ref{fig:model_protocol}(a).
Here $\theta$ is the kick strength. A staggered onsite offset of this type can be produced by a controllable optical superlattice with twice the period of the primary lattice~\cite{SebbyStrabley2006}.  The full time-dependent Hamiltonian is
\begin{equation}
	\hat H(t)=\hat H_{\mathrm{WS}}+\hat H_{\mathrm K}(t),
	\label{eq:full_hamiltonian}
\end{equation}
and defines a Floquet system with driving period $\tau$~\cite{Eckardt2017}.

Because $\hat S^2=\hat I=\sum_{n=-\infty}^{\infty}|n\rangle\langle n|$, a single kick generates
\begin{equation}
	\hat U_{\mathrm K}
	=\exp\!\left(-i\frac{\theta}{2}\hat S\right)
	=\cos\frac{\theta}{2}\,\hat I
	-i\sin\frac{\theta}{2}\,\hat S.
	\label{eq:UK_real}
\end{equation}
The two complementary representations of Eq.~\eqref{eq:UK_real} are
worth emphasizing. In real space the operator is diagonal: it only imprints
opposite phases on even and odd sites and therefore cannot change the
instantaneous site density, since 
\begin{equation}
	\hat S|n\rangle=(-1)^n |n\rangle,
	\qquad
	\hat U_{\mathrm K}|n\rangle
	=\exp\!\left(i\frac{(-1)^{n+1} \theta}{2}\right) |n\rangle.
	\label{eq:kick_real_action}
\end{equation}
In quasimomentum space,
\begin{equation}
	\hat S|k\rangle=|k+\pi\rangle,
	\qquad
	\hat U_{\mathrm K}|k\rangle
	=\cos\frac{\theta}{2}|k\rangle
	-i\sin\frac{\theta}{2}|k+\pi\rangle.
	\label{eq:kick_momentum_action}
\end{equation}

The same physical pulse therefore looks like a tunable beam splitter in quasimomentum space between quasimomenta separated by $\pi$.  In particular, $\theta=0$ gives no mixing, $\theta=\pi/2$ gives an equal-amplitude splitting, and $\theta=\pi$ completely exchanges the two sectors. This distinction is
essential: the kick creates two coherent propagation channels, but the
branches do not separate in real space until the subsequent Wannier--Stark
evolution.

The connection to quantum time mirrors is particularly transparent for
$\theta=\pi$, where $\hat U_{\mathrm K}=-i\hat S$. Conjugation by $\hat S$
reverses the sign of the hopping term in Eq.~\eqref{eq:HWS}, while leaving
the linear-potential term unchanged. The kick is therefore related to the
band-exchange operation used in quantum time mirrors~\cite{Szpak2019}, but
does not reverse the full Wannier--Stark Hamiltonian. In the present protocol,
complete or partial quasimomentum mixing is used repeatedly as a coin
operation synchronized with half-Bloch-period propagation.

\section{Quasimomentum-encoded quantum walk}
\label{sec:quantum_walk}

We begin with an ideal one-dimensional discrete-time quantum
walk~\cite{Aharonov1993,Kempe2003}. It acts on
$\mathcal H_{\mathrm w}\otimes\mathcal H_{\mathrm c}$, where
$\mathcal H_{\mathrm w}=\ell^2(\mathbb Z)$ is the walker space and
$\mathcal H_{\mathrm c}=\operatorname{span}\{|+\rangle,|-\rangle\}$ is the
coin space. We write the product states as
$|j,\pm\rangle=|j\rangle\otimes|\pm\rangle$, with $j\in\mathbb Z$ the
abstract walker index, distinct from the microscopic lattice index $n$.
The coin-rotation and conditional-shift operators are
\begin{subequations}
\begin{align}
	\hat C(\theta)&=\hat I_{\mathrm w}\otimes e^{-i\theta\hat\sigma_x/2},
	\label{eq:coin_operator}\\
	\hat{T}&=\sum_j\bigl(
	|j+1,+\rangle\langle j,+|
	+|j-1,-\rangle\langle j,-|\bigr),
	\label{eq:conditional_shift_operator}
\end{align}
\end{subequations}
where $\hat I_{\mathrm w}=\sum_j|j\rangle\langle j|$ and
$\hat\sigma_x=|+\rangle\langle-|+|-\rangle\langle+|$. Their actions are
\begin{subequations}
\begin{align}
	\hat C(\theta)|j,\pm\rangle
	&=\cos\frac{\theta}{2}|j,\pm\rangle
	-i\sin\frac{\theta}{2}|j,\mp\rangle,
	\label{eq:app_coin}\\
	\hat{T}|j,\pm\rangle&=|j\pm1,\pm\rangle.
	\label{eq:app_shift}
\end{align}
\end{subequations}
The coin rotation leaves the walker at the same position, whereas the
conditional shift moves it according to the coin state. A standard walking step therefore consists of a coin rotation
$\hat C(\theta)$ followed by a conditional shift $\hat{T}$.
Its realization in the kicked Wannier--Stark lattice is analyzed below.

We observe the system immediately before each kick and denote the state at
$t_m=m\tau^-$ by $|\psi_m\rangle = |\psi(t_m)\rangle$.  The superscripts $-$ and $+$ distinguish
the instants immediately before and after an ideal pulse.  With this
convention, one stroboscopic step [Fig.~\ref{fig:model_protocol}(c)] first creates a quasimomentum superposition and
then lets its two components execute a half Bloch cycle,
\begin{equation}
	m\tau^-
	\xrightarrow{\ \hat U_{\mathrm K}\ }
	m\tau^+
	\xrightarrow{\ \hat U_{\mathrm{WS}}(\tau)\ }
	(m+1)\tau^-,
	\label{eq:protocol_chain}
\end{equation}
and therefore
\begin{equation}
	\hat U_{\mathrm{step}}
	=\hat U_{\mathrm{WS}}(\tau)\hat U_{\mathrm K},
	\qquad
	|\psi_m\rangle=\hat U_{\mathrm{step}}^{m}|\psi_0\rangle.
	\label{eq:step_operator}
\end{equation}

\begin{figure*}[t]
	\centering
	\includegraphics[width=\textwidth]{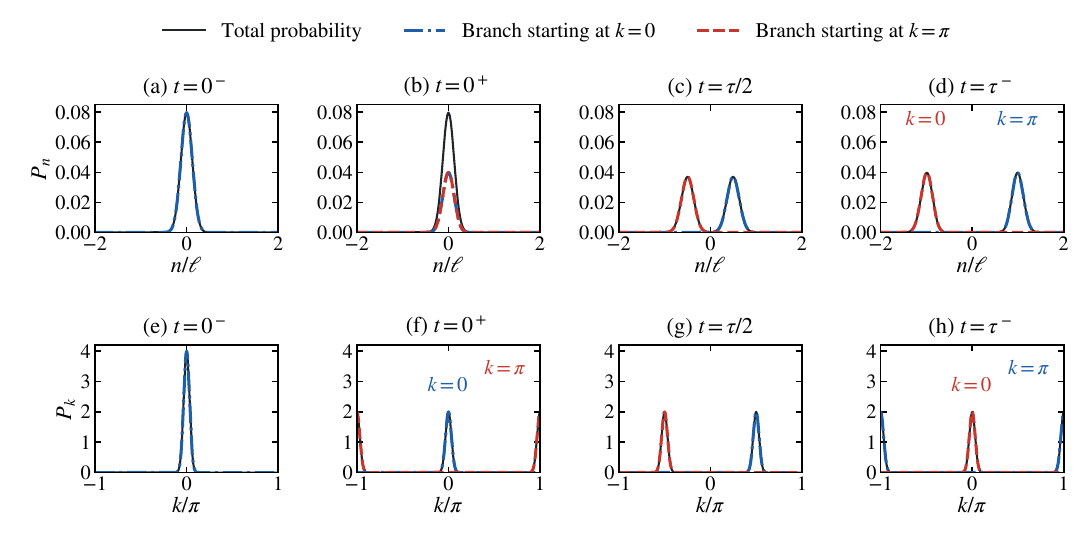}
	\caption{Wave-packet dynamics during one stroboscopic walking step.  The
		upper row shows the real-space probability distribution and the lower row
		the corresponding quasimomentum probability density.  Panels (a) and (e) give the
		initial Gaussian packet at $t=0^-$.  A balanced staggered kick leaves the
		real-space density unchanged [panel (b)] but coherently splits the quasimomentum
		distribution between $k=0$ and $k=\pi$ [panel (f)].  During the following
		half Bloch cycle, the two components move in opposite directions in real space [panel (c)], while both advance at the same rate in quasimomentum space [panel (g)].  At $t=\tau^-$ they are centered near $n=\pm\ell$, with
		$\ell=4J/F$, and their quasimomentum-sector labels have been exchanged [panels
		(d) and (h)].  The points $k=-\pi$ and $k=\pi$ denote the same
		Brillouin-zone boundary. Black curves show the coherent total probabilities.
Blue dash-dotted and red dashed curves follow the components starting the first
free interval near $k=0$ and $k=\pi$; their colors are retained when the
quasimomentum labels exchange. The parameters are $J/F=10$ and $\sigma_x=5$.}\label{fig:single_step}
\end{figure*}

We now resolve the schematic step in Fig.~\ref{fig:model_protocol}(c)
into the exact wave-packet dynamics.
We examine four characteristic instants:
$0^-$, $0^+$, $\tau/2$, and $\tau^-$, as shown in Fig.~\ref{fig:single_step}.  This makes clear, in order, how the
kick creates two quasimomentum components without changing the position density,
how the common static force sends them in opposite real-space directions,
and how the half Bloch cycle finally exchanges their quasimomentum labels.  In the narrow-packet description, these
three processes correspond to the coin rotation $\hat C(\theta)$,
conditional shift $\hat{T}$, and exchange of the coin labels.

\subsection{Coherent quasimomentum splitting at the kick}
\label{subsec:momentum_splitting}

For concreteness, we take the wave packet at $t=0^-$ to have a Gaussian envelope, as shown in Fig.~\ref{fig:single_step}(a),
\begin{equation}
	\langle n|\psi(0^-)\rangle
	=\mathcal N_x
	\exp\!\left(-\frac{n^2}{4\sigma_x^2}\right),
	\label{eq:initial_gaussian}
\end{equation}
with $\mathcal N_x$ the normalization factor.
The real-space width
$\sigma_x$ sets the quasimomentum resolution: for the Gaussian convention in
Eq.~\eqref{eq:initial_gaussian}, the quasimomentum width satisfies $\sigma_k \approx 1/(2\sigma_x)$. The corresponding initial state in quasimomentum space is
\begin{subequations}
	\begin{eqnarray}
		|\psi(0^-)\rangle &=& \int_{-\pi}^{\pi}dk\,\phi(k)|k\rangle,
		\label{eq:initial_momentum}\\
		\phi(k) &=& \langle k|\psi_0\rangle
		\approx \mathcal N_k
		\exp\!\left(-\frac{k^2}{4\sigma_k^2}\right).
		\label{eq:initial_momentum_gaussian}
	\end{eqnarray}
\end{subequations}
This state is centered in the Brillouin zone, as shown in Fig.~\ref{fig:single_step}(e).

The kick at $t=0$ does not change the real-space probability distribution.
It nevertheless splits the packet in quasimomentum space,
\begin{equation}
	\begin{split}
		|\psi(0^+)\rangle={}&\hat U_{\mathrm K}|\psi(0^-)\rangle\\
		={}&\cos\frac{\theta}{2}\int_{-\pi}^{\pi}dk\,\phi(k)|k\rangle
		\\
		&-i\sin\frac{\theta}{2}\int_{-\pi}^{\pi}dk\,\phi(k)|k+\pi\rangle.
	\end{split}
	\label{eq:state_after_kick}
\end{equation}
One component remains near the center of the Brillouin zone, while the other
is transferred to its boundary. We assume a narrow
	quasimomentum distribution, $\sigma_k\ll\pi$, so that the two components can be
	resolved. For $\theta=\pi/2$ the two components have
equal weight.  This explains Fig.~\ref{fig:single_step}(b) and (f): the density in real space is unchanged at the kick, but the quasimomentum
distribution is divided between $k\simeq0$ and $k\simeq\pi$.  The peaks at
$k=-\pi$ and $k=+\pi$ are periodic images of the same zone-boundary
component, and should not be counted as two branches.

This is the direct analogue of the coin rotation in
	Eq.~\eqref{eq:app_coin}. Identifying the packets near $k=0$ and $k=\pi$
	with $|+\rangle$ and $|-\rangle$, respectively, shows that
$\hat U_{\mathrm K}$ mixes them with the same amplitudes as $\hat C(\theta)$.
	The coin is encoded in two quasimomentum states rather than in an
independent spin or hyperfine degree of freedom. The static-force evolution
subsequently converts this hidden quasimomentum distinction into a visible
spatial separation.

\subsection{Opposite motion during the free half Bloch cycle}
\label{subsec:counterpropagation}

For $0<t<\tau$, both components in Eq.~\eqref{eq:state_after_kick} evolve under
$\hat H_{\mathrm{WS}}$.  
For narrow quasimomentum distributions, the wave-packet centers follow
the single-band semiclassical equations
\cite{Houston1940,SundaramNiu1999,Hartmann2004},
\begin{equation}
	\dot{k}=F,
	\qquad
	\dot{x}=\frac{\partial E(k)}{\partial k}=2J\sin k.
	\label{eq:semiclassical_equations}
\end{equation}
Let $\mu=0$ denote the branch initially centered at $k=0$, and $\mu=1$ the
branch initially centered at $k=\pi$.  Their quasimomenta and group velocities are
\begin{subequations}
	\label{eq:branch_dynamics}
	\begin{align}
		k_\mu(t)&=\mu\pi+Ft,
		\\
		v_\mu(t)&=(-1)^\mu 2J\sin(Ft).
	\end{align}
\end{subequations}
Thus the two branches drift through quasimomentum space at the
same rate, as shown in Fig.~\ref{fig:single_step}(g), but have opposite group
velocities in real space as shown in Fig.~\ref{fig:single_step}(c). The relation
$v_1(t)=-v_0(t)$ holds throughout the interval $0<t<\tau$.
In particular, for $0<t<\tau$, the branch originating
near $k=0$ moves toward increasing $n$, whereas the branch originating near
$k=\pi$ moves toward decreasing $n$.  This unidirectional motion over each
step is the reason for choosing $\tau=T_B/2$.

Integrating the velocity over one half Bloch period $\tau$ gives
\begin{equation}
	x_\mu(\tau)= \int_0^{\tau} v_{\mu} (t) dt
	=(-1)^\mu\frac{4J}{F} = (-1)^{\mu} \ell.
	\label{eq:branch_displacement}
\end{equation}
Therefore, $\ell$ in Eq.~\eqref{eq:half_period_map} is the characteristic
step displacement in the narrow-quasimomentum limit. In this description,
the two wave packets have the endpoint maps
\begin{subequations}
	\label{eq:endpoint_map}
	\begin{align}
		(n=0,k=0)&\longrightarrow(n=+\ell,k=\pi),
		\\
		(n=0,k=\pi)&\longrightarrow(n=-\ell,k=0),
	\end{align}
\end{subequations}
where the final quasimomenta are reduced modulo $2\pi$, as shown schematically
in Fig.~\ref{fig:model_protocol}(c) and numerically in Fig.~\ref{fig:single_step}(d) and (h).
The corresponding operation in an ideal discrete-time quantum walk is
\begin{equation}
\hat C(\pi)\hat{T}|j=0,\pm\rangle
=-i|j=\pm1,\mp\rangle,
\label{eq:effective_shift_exchange}
\end{equation}
which combines the conditional shift with an exchange of the coin labels. 
The factor $-i$ is a global phase and does not affect the probability distribution.

The semiclassical endpoint maps in Eq.~\eqref{eq:endpoint_map} can be checked
directly using the exact Wannier--Stark propagator in
Eq.~\eqref{eq:half_period_map}~\cite{Hartmann2004,Korsch2003}.
For the Gaussian initial state in
Eq.~\eqref{eq:initial_momentum_gaussian}, the quasimomentum center shifts
from $k=0$ to $k=\pi$, while the mean position changes from $\bar n(0)=0$
to $\bar n(\tau)\simeq\ell e^{-\sigma_k^2/2}$
(see Appendix~\ref{app:exact_wavepacket_displacement}).
The component initially centered at $k=\pi$ instead reaches $k=0$ with
$\bar n(\tau)\simeq-\ell e^{-\sigma_k^2/2}$.
These results recover Eq.~\eqref{eq:endpoint_map} as $\sigma_k\to0$.
Resolving the two momentum sectors and neighboring walker packets
initially requires $\sigma_k\ll\pi$ and $\sigma_x\ll\ell$, respectively. Since
$\sigma_x\simeq1/(2\sigma_k)$, the initial width must balance momentum
resolution against spatial overlap.

In the narrow-packet regime, the exact lattice dynamics admits
an effective coin--shift--exchange description. The states $|j,+\rangle$
and $|j,-\rangle$ represent packets centered near $n=j\ell$ with
quasimomenta $0$ and $\pi$, respectively.
The corresponding ideal quantum-walk step is therefore
\begin{equation}
	\hat U_{\mathrm{QW}}=
	i\hat C(\pi)\hat{T}\hat C(\theta).
	\label{eq:effective_walk_step}
\end{equation}
The factor $i$ compensates the overall phase $-i$ in
Eq.~\eqref{eq:effective_shift_exchange}.
The microscopic step in Eq.~\eqref{eq:step_operator} is exact for
arbitrary $\theta$ within the single-band impulsive model. Its
identification with this ideal spatial walk assumes narrow quasimomentum
distributions and negligible packet overlap. For finite-width packets,
the momentum-dependent phase in Eq.~\eqref{eq:half_period_map} need not
produce a rigid shift, and deviations can accumulate over repeated steps.
These finite-width effects are examined in Sec.~\ref{subsec:balanced_walk}.
The kick strength controls the coin angle independently of the step
scale $\ell=4J/F$, without requiring internal-state rotations.
Repeating this coin--shift--exchange process converts a Bloch oscillation into
a coherently branching network of quantum-walk paths.

\section{From Bloch oscillations to quantum walks}
\label{sec:bloch_to_walk}

Section~\ref{sec:quantum_walk} provides a direct physical picture of the quantum-walk mechanism.  In particular, the kick strength
$\theta$ controls the coherent mixing between two quasimomentum sectors
separated by $\pi$.  We now examine the three representative regimes
$\theta=0$, $\pi/2$, and $\pi$.

\begin{figure*}[t]
	\centering
	\includegraphics[width=\textwidth]{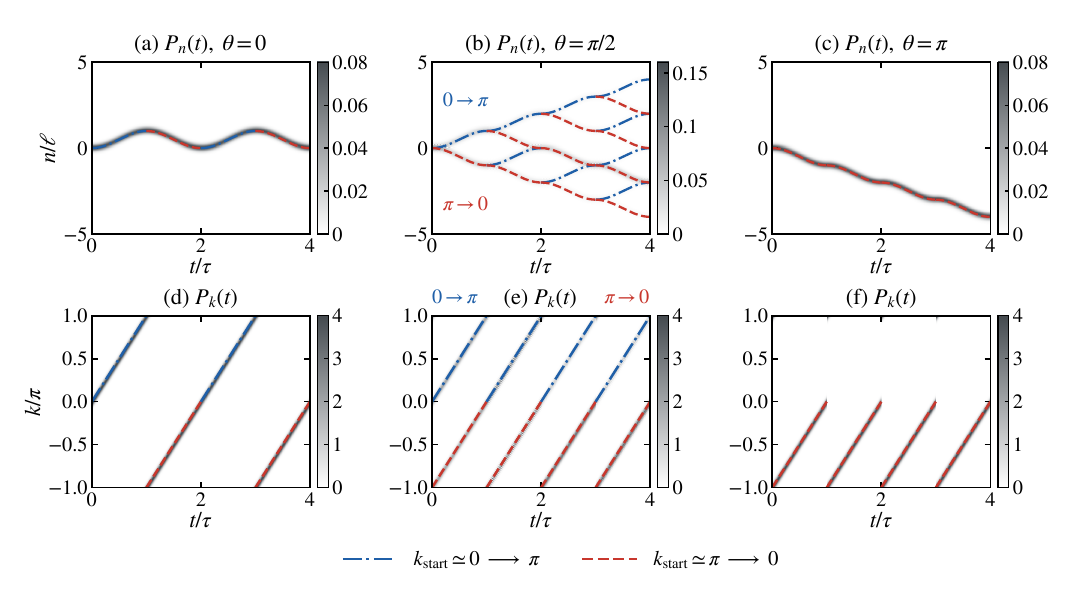}
	\caption{From Bloch oscillations to quantum-walk dynamics.  Panels
		(a)--(c) show the time-resolved real-space probability $P_n(t)$ for
		(a) $\theta=0$, (b) $\theta=\pi/2$, and (c) $\theta=\pi$,
		respectively.  Panels (d)--(f) show the corresponding
		quasimomentum-space probability density $P_k(t)$.  For $\theta=0$, the packet
		performs a bounded Bloch oscillation.  A balanced kick produces a
		coherently branching quantum walk, whereas complete quasimomentum
		exchange generates directed transport.  The kicks occur at $t=m\tau$,
		with $\tau=T_B/2$.  The numerical parameters are $J/F=10$ and
		$\sigma_x=5$, giving a step length $\ell=4J/F=40$.  The points
		$k=-\pi$ and $k=\pi$ represent the same boundary of the first
		Brillouin zone. Grayscale maps show the full coherent densities.
Blue dash-dotted and red dashed lines are center guides for
components starting each free interval near $k=0$ and $k=\pi$, respectively.}
	\label{fig:multistep_regimes}
\end{figure*}

To display the multistep dynamics in both representations,
we introduce the time-resolved site probabilities and quasimomentum probability density
\begin{subequations}
	\label{eq:time_resolved_probabilities}
	\begin{align}
		P_n(t)&=|\langle n|\psi(t)\rangle|^2,
		\label{eq:real_space_probability}
		\\
		P_k(t)&=|\langle k|\psi(t)\rangle|^2.
		\label{eq:quasimomentum_probability}
	\end{align}
\end{subequations}
The normalizations are $\sum_nP_n=1$ and
$\int_{-\pi}^{\pi}P_k\,dk=1$.
The resulting dynamics in the three representative regimes is summarized in
Fig.~\ref{fig:multistep_regimes}.

\subsection{\texorpdfstring{$\theta=0$}{theta=0}: Bloch oscillations}
\label{subsec:bloch_limit}

For $\theta=0$, the kick operator reduces to the identity,
$\hat U_{\mathrm K}=\hat I$, and the dynamics is governed entirely by the
Wannier--Stark Hamiltonian.  The wave packet therefore undergoes ordinary
Bloch oscillations in real space, as shown in
Fig.~\ref{fig:multistep_regimes}(a).

In quasimomentum space, a packet initially centered at $k=0$ moves toward
increasing quasimomentum according to Eq.~\eqref{eq:branch_dynamics}, as shown
in Fig.~\ref{fig:multistep_regimes}(d).  After one half Bloch period, its
center is displaced by approximately $+\ell$ in real space and reaches the Brillouin-zone
boundary,
\begin{equation}
	k(\tau)=\pi\equiv-\pi.
	\label{eq:zone_boundary_identification}
\end{equation}
The apparent jump from $k=\pi$ to $k=-\pi$ reflects the periodic identification
of the Brillouin-zone boundaries and does not represent a reversal of the
quasimomentum motion.  During the following half period, the packet returns
to its initial position and quasimomentum.  The complete motion therefore has
the Bloch period $T_B=2\tau$, and the real-space distribution remains bounded
rather than forming a growing network of quantum-walk paths.

\subsection{\texorpdfstring{$\theta=\pi/2$}{theta=pi/2}: Balanced quantum walk}
\label{subsec:balanced_walk}

For $\theta=\pi/2$, Eq.~\eqref{eq:kick_momentum_action} shows that each kick
splits an incoming single-sector component equally between the two quasimomentum sectors.  The
real-space probability is unchanged at the instant of the kick, whereas the
quasimomentum distribution is coherently divided between quasimomenta separated by
$\pi$.  During the subsequent half Bloch cycle, the component originating
near $k=0$ moves toward increasing $n$, while that originating near $k=\pi$
moves toward decreasing $n$, as shown in Figs.~\ref{fig:multistep_regimes}(b) and (e). 
After the first free interval, the two components
are separated by approximately $2\ell$.

The same process is repeated at every kick.  Each existing branch is divided
into two quasimomentum components, which subsequently propagate in opposite
directions. Paths arriving at the same
position and in the same quasimomentum sector interfere coherently.  The
result is the branching pattern in Fig.~\ref{fig:multistep_regimes}(b), rather
than the binomial distribution of a classical random walk.  In
quasimomentum space, Fig.~\ref{fig:multistep_regimes}(e) shows that the two
components advance with the same acceleration-theorem slope, $\dot{k}=F$,
while remaining separated by $\pi$ between consecutive kicks.

\begin{figure}[!t]
\centering
\includegraphics[width=\columnwidth]{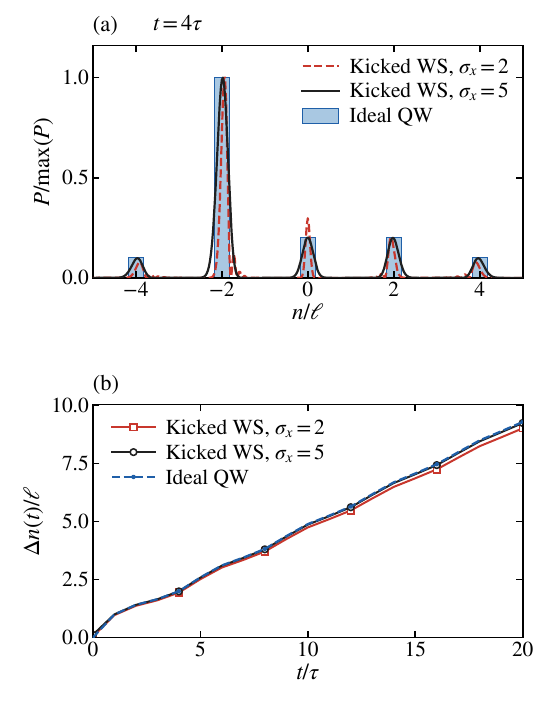}
\caption{Finite-width robustness of ballistic spreading at $\theta=\pi/2$.
(a) Real-space probability profiles at $t=4\tau$ for $\sigma_x=2$
(red dashed curve) and $\sigma_x=5$ (black solid curve), compared with the
ideal walker distribution (blue bars). Each profile is divided by its own
maximum; the ideal coordinate $j$ is plotted on the $n/\ell$ axis.
(b) Standard deviations $\Delta n(t)/\ell$ for the same microscopic packets
(red open squares and black open circles), compared with the ideal value
$\Delta j_m$ (blue dashed curve). Markers share the times
$t/\tau=0,4,\ldots,20$. The ideal benchmark is defined in
Eq.~\eqref{eq:ideal_benchmark}. The exact lattice evolution retains the full
quasimomentum-dependent phase. Snapshots are taken immediately before the
kicks, at $t=m\tau^-$. The parameters are $J/F=10$ and $\ell=40$.}
\label{fig:std}
\end{figure}

To test this correspondence over repeated steps, we compare the
exact lattice dynamics with the corresponding ideal quantum walk generated by the step operator
in Eq.~\eqref{eq:effective_walk_step}:
\begin{subequations}\label{eq:ideal_benchmark}
\begin{align}
|\Psi_m^{\mathrm{id}}\rangle&=\hat U_{\mathrm{QW}}^m|j=0,+\rangle,\\
P^{\mathrm{id}}_j(m)&=\sum_{s=\pm}|\langle j,s|\Psi_m^{\mathrm{id}}\rangle|^2.
\end{align}
\end{subequations}
Here $P^{\mathrm{id}}_j(m)$ is the ideal position distribution at site $j$ after $m$ steps.
The microscopic initial packets have the Gaussian form in
Eq.~\eqref{eq:initial_gaussian}, centered at $n=k=0$. 
Their centers and coin labels match the ideal preparation,
while their spatial widths remain finite. 
Figure~\ref{fig:std}(a) compares the probability profiles at
$t/\tau=4$ for $\sigma_x=2,5$, using the coordinates $n/\ell$
and $j$ and the peak normalization specified in the caption.
The $\sigma_x=5$ packet closely follows the ideal peak pattern, while
$\sigma_x=2$ shows more visible distortions from quasimomentum-dependent
propagation.

The spreading is conveniently characterized by the standard deviation
\begin{subequations}
	\label{eq:walk_moments}
	\begin{align}
		\bar n(t)
		&=\sum_n nP_n(t),
		\label{eq:mean_position}
		\\
		\Delta n(t)
		&=
		\sqrt{\sum_n(n-\bar n(t))^2P_n(t)}
		.
		\label{eq:position_width}
	\end{align}
\end{subequations}
The ideal standard deviation $\Delta j_m$ is obtained analogously
from $P_j^{\mathrm{id}}(m)$.
Figure~\ref{fig:std}(b) compares $\Delta n(t)/\ell$ with $\Delta j_m$
at the stroboscopic times $t=m\tau^-$.
Both microscopic cases exhibit approximately ballistic growth
over the simulated interval $0\leq t/\tau\leq20$,
	\begin{equation}
		\Delta n(t)\propto t,\qquad t=m\tau^-.
		\label{eq:ballistic_scaling}
	\end{equation}
This differs from the diffusive scaling
$\Delta n(t)\propto\sqrt{t}$ of a classical random
walk~\cite{Aharonov1993,Kempe2003}.
The narrower quasimomentum distribution at $\sigma_x=5$
gives closer agreement with the ideal spreading rate; $\sigma_x=2$
shows larger finite-width corrections. This comparison tests the
effective coin--shift--exchange description without assuming rigid
wave-packet propagation.

\subsection{\texorpdfstring{$\theta=\pi$}{theta=pi}: Directed transport}
\label{subsec:directed_limit}

For $\theta=\pi$, the kick completely exchanges the two quasimomentum sectors.
Consider a packet initially centered at $n=0$ and $k=0$.  The first kick moves
it to the Brillouin-zone boundary without changing its real-space density.
The following half Bloch cycle then brings its quasimomentum back to $k=0$
and displaces its center by approximately $-\ell$.  One complete step therefore implements
the approximate wave-packet map
\begin{equation}
	(n,k=0)
	\xrightarrow{\ \hat U_{\mathrm K}\ }
	(n,k=\pi)
	\xrightarrow{\ \hat U_{\mathrm{WS}}(\tau)\ }
	(n-\ell,k=0).
	\label{eq:directed_step_map}
\end{equation}
Because the quasimomentum label returns to $k=0$ after every step, the same
displacement is repeated, giving
\begin{equation}
	\bar n(t=m \tau^-)\simeq-m\ell.
	\label{eq:directed_mean_position}
\end{equation}
This directed motion is visible in Fig.~\ref{fig:multistep_regimes}(c).  The
curved motion within each interval is one half-cycle of a Bloch oscillation, while the net
displacement accumulated over every half period is approximately $-\ell$.

Figure~\ref{fig:multistep_regimes}(f) also makes the origin of the negative
real-space displacement transparent.  Immediately after each kick, the packet
is located at the zone boundary, represented as $k=-\pi$.  Between kicks its
quasimomentum still increases according to $\dot{k}=F$, moving from
$k=-\pi$ to $k=0$.  Over this half of the band the group velocity
$v(k)=2J\sin k$ is negative, so the packet moves toward decreasing $n$.
A packet initially centered near $k=\pi$ would
undergo the opposite sequence and move toward increasing $n$.
The directed motion is analogous to the Bloch
	shuttle~\cite{Breid2007}, with half-period force reversals replaced
	by quasimomentum-exchange kicks under a constant force.

The three regimes are continuously connected by the kick strength $\theta$.
For a single pulse, the weights of the unchanged and exchanged quasimomentum
components are $\cos^2(\theta/2)$ and $\sin^2(\theta/2)$, respectively. These
weights cannot be treated as classical transition probabilities because the
amplitudes retain their relative phase and interfere during subsequent steps.
For small $\theta$, weak quasimomentum mixing gives dynamics
	initially close to Bloch oscillations; $\theta=\pi/2$ produces balanced
	coherent branching, whereas $\theta\to\pi$ approaches complete exchange
	and directed transport. The exact step operator in
	Eq.~\eqref{eq:step_operator} determines the evolution for arbitrary
	$\theta$.
	
\section{Conclusion}
\label{sec:conclusion}

	We have proposed a single-band quantum walk with a coin encoded in
	two quasimomentum sectors. Spatially staggered kicks set the coin
	rotation, while half-Bloch-period Wannier--Stark evolution provides
	conditional displacement and quasimomentum-label exchange under a
	constant force. This construction uses intrinsic Bloch motion to
	implement a repeatable conditional-transport operation, without
	requiring additional internal-state rotations or inter-miniband
	Zener transitions. Its distinction from Bloch--Zener walks lies in
	the pulsed coin mechanism and synchronization, while both encodings
	use lattice motion as an effective coin.

	The quasimomentum encoding developed here also suggests extensions
	to quantum walks with higher-dimensional coins. A possible example
	is a three-state walk using kicks with a spatial period of three
	sites, synchronized with free evolution over $T_B/3$. The coin
	could then be encoded in three quasimomentum sectors separated
	by $2\pi/3$. 
	Such extensions could clarify the role of coin dimensionality in
	quantum interference and transport within a single Bloch band.
	A detailed investigation of these extensions is left for future work.


\appendix

\section{Wave-packet displacement from the exact half-period propagator}
\label{app:exact_wavepacket_displacement}

	To check the semiclassical endpoint maps in
	Eq.~\eqref{eq:endpoint_map}, consider a normalized wave packet
	initially centered at $n=0$ and $k=\mu\pi$, with $\mu=0,1$:
	\begin{equation}
		|\psi_\mu(0)\rangle
		=\int_{-\pi}^{\pi}dq\,g(q)|q+\mu\pi\rangle,
		\qquad
		\int_{-\pi}^{\pi}dq\,|g(q)|^2=1.
		\label{eq:app_initial_sector_packet}
	\end{equation}
	Here $q$ measures quasimomentum relative to the initial packet center.
	For $\mu=0$, $g(q)$ is the envelope $\phi(q)$ in
	Eq.~\eqref{eq:initial_momentum_gaussian}; the $\mu=1$ packet has the
	same envelope shifted by $\pi$. All quasimomenta are understood
	modulo $2\pi$.
	
	Writing $a_\mu=(-1)^\mu\ell$, Eq.~\eqref{eq:half_period_map}
	gives the exact evolved state
	\begin{equation}
		|\psi_\mu(\tau)\rangle
		=\int_{-\pi}^{\pi}dq\,g(q)
		e^{-ia_\mu\sin q}|q+(\mu+1)\pi\rangle.
		\label{eq:finite_width_propagated_packet}
	\end{equation}
	The quasimomentum distribution is therefore shifted rigidly by $\pi$,
	so its center changes from $k=0$ to $k=\pi$ for $\mu=0$, and from
	$k=\pi$ to $k=0$ for $\mu=1$.
	
	In the quasimomentum representation, the position operator is
	$\hat n=i\partial_q$. The mean position follows by
	differentiating the propagation phase:
	\begin{equation}
		\begin{aligned}
			\bar n_\mu(\tau)
			&=\int_{-\pi}^{\pi}dq\,g^*(q)e^{ia_\mu\sin q}
			i\partial_q\!\left[g(q)e^{-ia_\mu\sin q}\right]\\
			&=\int_{-\pi}^{\pi}dq\,g^*(q)
			\left[i\partial_qg(q)+a_\mu\cos q\,g(q)\right]\\
			&=\bar n_\mu(0)+a_\mu\langle\cos q\rangle.
		\end{aligned}
		\label{eq:app_exact_mean_displacement}
	\end{equation}
	The averages here use the initial distribution $|g(q)|^2$.
	For the envelope considered here,
	$\bar n_\mu(0)=0$.
	
	Using the narrow Gaussian in
	Eq.~\eqref{eq:initial_momentum_gaussian} and neglecting its
	exponentially small zone-edge tails gives
	\begin{equation}
		\begin{aligned}
			\langle\cos q\rangle
			&\simeq\frac{1}{\sqrt{2\pi}\sigma_k}
			\int_{-\infty}^{\infty}dq\,
			e^{-q^2/(2\sigma_k^2)}\cos q\\
			&=e^{-\sigma_k^2/2}.
		\end{aligned}
		\label{eq:app_gaussian_cos_average}
	\end{equation}
		Combining Eqs.~\eqref{eq:app_exact_mean_displacement} and
		\eqref{eq:app_gaussian_cos_average} yields
	\begin{equation}
		\bar n_\mu(\tau)
		\simeq(-1)^\mu\ell e^{-\sigma_k^2/2}.
		\label{eq:app_gaussian_displacement}
	\end{equation}
	Equation~\eqref{eq:app_gaussian_displacement} retains the full
	propagation phase; the approximation concerns the Gaussian envelope
	and exponentially small lattice and zone-edge
	corrections~\cite{Hartmann2004}.
	The relative correction to the semiclassical displacement is
	$1-e^{-\sigma_k^2/2}=\sigma_k^2/2+O(\sigma_k^4)$,
	so the endpoint maps in Eq.~\eqref{eq:endpoint_map} are recovered
	as $\sigma_k\to0$.
	For $\sigma_x=5$ and $\ell=40$, the displacement magnitude
	is $39.8005$.

\begin{acknowledgments}
	This research was supported by the National Natural Science Foundation of China (NSFC) under Grant No. 12305032 and Zhejiang Provincial Natural Science Foundation of China under Grant No. LQ23A050003.
\end{acknowledgments}

\end{document}